\documentclass[conference]{IEEEtran}
\IEEEoverridecommandlockouts
\usepackage{cite}
\usepackage{amsmath,amssymb,amsfonts}
\usepackage{graphicx}
\usepackage{textcomp}
\usepackage{xcolor}
\usepackage{booktabs}
\usepackage{colortbl}  %
\usepackage{xspace}
\usepackage[hyphens]{url}
\usepackage{tikz}
\usetikzlibrary{arrows.meta,decorations.pathreplacing,calc,positioning}
\definecolor{psInk}{HTML}{52514E}
\definecolor{psBlue}{HTML}{2A78D6}
\definecolor{psBlueFill}{HTML}{E4EEFA}
\definecolor{psOrange}{HTML}{EB6834}
\definecolor{psAqua}{HTML}{1BAF7A}
\definecolor{psAquaFill}{HTML}{E2F4ED}
\definecolor{psGreyFill}{HTML}{F3F2EE}
\tikzset{
  psbox/.style={draw=#1, rounded corners=2pt, align=center, inner sep=2pt, line width=0.6pt},
  psarr/.style={-{Stealth[length=3.5pt]}, psInk, line width=0.6pt},
  pics/knob/.style={code={
    \foreach \a in {225,195,...,-45} \draw[psInk!70, line width=0.4pt] (\a:3.9mm) -- (\a:4.6mm);
    \draw[psOrange, line width=1.1pt] (225:4.25mm) arc[start angle=225, end angle=#1, radius=4.25mm];
    \fill[psGreyFill] (0,0) circle (3.2mm);
    \draw[psInk, line width=0.6pt] (0,0) circle (3.2mm);
    \draw[psOrange, line width=1.3pt, line cap=round] (0,0) -- (#1:2.6mm);
    \fill[psInk] (0,0) circle (0.45mm);
    \node[font=\tiny, psInk, anchor=north east, inner sep=0.5pt] at (225:4.7mm) {0.01};
    \node[font=\tiny, psInk, anchor=north west, inner sep=0.5pt] at (-45:4.7mm) {0.99};
  }},
}
\tikzset{
  pics/mic/.style={code={
    \draw[psInk, fill=psGreyFill, line width=0.5pt, rounded corners=0.85mm] (-0.85mm,0.3mm) rectangle (0.85mm,3.6mm);
    \draw[psInk, line width=0.5pt] (-1.45mm,1.7mm) arc[start angle=180, end angle=360, radius=1.45mm];
    \draw[psInk, line width=0.5pt] (0,0.25mm) -- (0,-1.1mm) (-0.8mm,-1.1mm) -- (0.8mm,-1.1mm);
  }},
  pics/robot/.style={code={
    \draw[psInk, line width=0.5pt] (0,1.7mm) -- (0,2.5mm); \fill[psInk] (0,2.75mm) circle (0.35mm);
    \draw[psInk, fill=psBlueFill, line width=0.5pt, rounded corners=0.6mm] (-1.9mm,-1.5mm) rectangle (1.9mm,1.7mm);
    \fill[psInk] (-0.8mm,0.45mm) circle (0.38mm) (0.8mm,0.45mm) circle (0.38mm);
    \draw[psInk, line width=0.45pt] (-0.75mm,-0.65mm) -- (0.75mm,-0.65mm);
    \draw[psInk, line width=0.5pt] (-1.9mm,0.1mm) -- (-2.35mm,0.1mm) (1.9mm,0.1mm) -- (2.35mm,0.1mm);
  }},
  pics/snow/.style={code={
    \foreach \a in {90,150,210} \draw[psBlue, line width=0.6pt, line cap=round] (\a:1.9mm) -- (\a+180:1.9mm);
    \foreach \a in {90,150,...,450} \draw[psBlue, line width=0.45pt, line cap=round]
      (\a:1.15mm) -- ++(\a+45:0.65mm) (\a:1.15mm) -- ++(\a-45:0.65mm);
  }},
  pics/flame/.style={code={
    \fill[psOrange] (0,-1.8mm) .. controls (-1.9mm,-1.7mm) and (-1.9mm,0.3mm) .. (-0.7mm,1.1mm)
      .. controls (-0.75mm,1.9mm) and (-0.2mm,2.4mm) .. (0.15mm,2.7mm)
      .. controls (0.25mm,1.7mm) and (1.95mm,1.1mm) .. (1.55mm,-0.6mm)
      .. controls (1.35mm,-1.5mm) and (0.75mm,-1.8mm) .. (0,-1.8mm) -- cycle;
    \fill[psOrange!35!yellow] (0,-1.5mm) .. controls (-1mm,-1.4mm) and (-0.9mm,-0.2mm) .. (-0.2mm,0.4mm)
      .. controls (0.1mm,-0.2mm) and (0.9mm,-0.3mm) .. (0.7mm,-0.9mm) .. controls (0.6mm,-1.3mm) .. (0,-1.5mm) -- cycle;
  }},
  pics/db/.style={code={
    \draw[psInk, fill=psGreyFill, line width=0.45pt] (-1.25mm,0.9mm) -- (-1.25mm,-0.9mm)
      arc[start angle=180, end angle=360, x radius=1.25mm, y radius=0.4mm] -- (1.25mm,0.9mm);
    \draw[psInk, fill=white, line width=0.45pt] (0,0.9mm) ellipse (1.25mm and 0.4mm);
  }},
  pics/person/.style={code={
    \fill[psInk!70] (0,1.35mm) circle (1.05mm);
    \fill[psInk!70] (-1.9mm,-1.9mm) .. controls (-1.9mm,0.1mm) and (1.9mm,0.1mm) .. (1.9mm,-1.9mm) -- cycle;
  }},
  pics/doc/.style={code={
    \draw[psAqua, fill=psAquaFill, line width=0.5pt, line join=round]
      (-1.6mm,-2mm) -- (-1.6mm,2mm) -- (0.7mm,2mm) -- (1.6mm,1.1mm) -- (1.6mm,-2mm) -- cycle;
    \draw[psAqua, line width=0.4pt] (0.7mm,2mm) -- (0.7mm,1.1mm) -- (1.6mm,1.1mm);
    \foreach \y/\l in {0.5/0.9, -0.3/1.0, -1.1/0.5} \draw[psAqua, line width=0.4pt] (-1mm,\y mm) -- (\l mm,\y mm);
  }},
  pics/dice/.style={code={
    \draw[psInk, fill=white, line width=0.5pt, rounded corners=0.6mm] (-1.6mm,-1.6mm) rectangle (1.6mm,1.6mm);
    \fill[psInk] (-0.8mm,0.8mm) circle (0.33mm) (0,0) circle (0.33mm) (0.8mm,-0.8mm) circle (0.33mm);
  }},
  pics/wave/.style={code={
    \draw[#1, line width=0.55pt, line cap=round, line join=round] (-2.4mm,0) -- (-1.8mm,0) -- (-1.4mm,0.9mm)
      -- (-1mm,-1.1mm) -- (-0.5mm,1.5mm) -- (0mm,-1.3mm) -- (0.5mm,1mm) -- (0.9mm,-0.6mm) -- (1.3mm,0.4mm)
      -- (1.7mm,0) -- (2.4mm,0);
  }},
  pics/wave/.default=psInk,
  pics/knobmini/.style={code={
    \foreach \a in {225,180,...,-45} \draw[psInk!60, line width=0.3pt] (\a:2.1mm) -- (\a:2.5mm);
    \draw[psOrange, line width=0.8pt] (225:2.3mm) arc[start angle=225, end angle=#1, radius=2.3mm];
    \fill[psGreyFill] (0,0) circle (1.6mm);
    \draw[psInk, line width=0.45pt] (0,0) circle (1.6mm);
    \draw[psOrange, line width=0.8pt, line cap=round] (0,0) -- (#1:1.3mm);
  }},
}

\usepackage{iftex}
\xspaceaddexceptions{\% \,}

\newcommand{\NSpoof}{178,495\xspace}
\newcommand{\NBona}{34,502\xspace}

\newcommand{\NConditions}{79\xspace}

\newcommand{\LeadLo}{0.1\xspace}
\newcommand{\LeadHi}{0.5\xspace}
\newcommand{\NGenLead}{8\xspace}

\newcommand{\NGenOnsetZero}{5\xspace}

\newcommand{\PrbFfiveEnvLow}{2.1--3.7\xspace}
\newcommand{\PrbFfiveEnvHigh}{19.8\xspace}
\newcommand{\PrbEtwoEnvLow}{1.3--2.2\xspace}
\newcommand{\PrbEtwoEnvHigh}{15.4\xspace}
\newcommand{\PrbOmniEnv}{1.1--2.0\xspace}
\newcommand{\PrbEtwoBandLow}{$-84$ to $-81$\xspace}
\newcommand{\PrbEtwoBandHigh}{$-57.5$\xspace}

\newcommand{\PrbSeedsN}{100\xspace}

\newcommand{\PrbSeedsDroneMax}{3\xspace}
\newcommand{\PrbSeedsColdMedian}{1.5\xspace}
\newcommand{\PrbSeedsColdNClips}{300\xspace}
\newcommand{\PrbSeedsColdNOver}{5\xspace}
\newcommand{\PrbSeedsMidMin}{1.0\xspace}
\newcommand{\PrbSeedsMidMax}{21.2\xspace}
\newcommand{\PrbSeedsMidNOver}{78\xspace}
\newcommand{\PrbSeedsHotMin}{3.9\xspace}
\newcommand{\PrbSeedsHotMeanMin}{15.4\xspace}
\newcommand{\PrbSeedsHotMeanMax}{19.1\xspace}
\newcommand{\SpkRealSpread}{0.193\xspace}

\newcommand{\SpkNReal}{100\xspace}
\newcommand{\SpkXttsSpreadLow}{0.015\xspace}

\newcommand{\SpkXttsDriftLow}{0.030\xspace}

\newcommand{\SpkXttsSpreadHigh}{0.093\xspace}

\newcommand{\SpkFishSpreadLow}{0.095\xspace}

\newcommand{\SpkFishSpreadHigh}{0.170\xspace}

\newcommand{\SpkZonosSpreadMin}{0.094\xspace}
\newcommand{\SpkZonosSpreadMax}{0.116\xspace}

\newcommand{\SpkFfiveDriftLow}{0.113\xspace}
\newcommand{\SpkFfiveDriftNullLow}{0.005\xspace}

\newcommand{\SpkEtwoSimLow}{0.636\xspace}

\newcommand{\SpkEtwoDriftLow}{0.237\xspace}
\newcommand{\SpkEtwoDriftNullLow}{0.012\xspace}

\newcommand{\SpkEtwoSimDef}{0.857\xspace}

\newcommand{\SpkZonePct}{95\xspace}

\newcommand{\ChanNAudible}{39,799\xspace}
\newcommand{\ChanNPrompts}{35\xspace}
\newcommand{\ChanPromptNoiItw}{2.68\xspace}
\newcommand{\ChanPromptNoiPod}{4.62\xspace}

\newcommand{\ChanDefNoiItwMin}{0.41\xspace}
\newcommand{\ChanDefNoiItwMax}{1.37\xspace}

\newcommand{\ChanDefNoiPodMax}{0.25\xspace}

\newcommand{\ChanTauNoiArItwMin}{0.10\xspace}
\newcommand{\ChanTauNoiArItwMax}{0.19\xspace}
\newcommand{\ChanTauNoiArPodMax}{0.02\xspace}

\newcommand{\ChanCarryArMin}{0.05\xspace}
\newcommand{\ChanCarryArMax}{0.17\xspace}

\newcommand{\ChanFfiveNoiItw}{0.51\xspace}
\newcommand{\ChanFfiveNoiPod}{0.14\xspace}

\newcommand{\ChanEtwoNoiItw}{1.04\xspace}
\newcommand{\ChanEtwoNoiPod}{0.70\xspace}

\newcommand{\ChanFlatMax}{0.10\xspace}
\newcommand{\ChanEtwoBadItw}{17\xspace}

\newcommand{\SpkFtEtwoTcm}{100\xspace}
\newcommand{\SpkFtEtwoNes}{90\xspace}
\newcommand{\SpkFtEtwoSpk}{100\xspace}
\newcommand{\SpkFtFfiveTcm}{0\xspace}

\newcommand{\SpkFtFfiveSpk}{100\xspace}

\newcommand{\SpkFtFishTcm}{23\xspace}
\newcommand{\SpkFtFishNes}{43\xspace}
\newcommand{\SpkFtFishSpk}{0\xspace}

\newcommand{\DetOffNBona}{5,178\xspace}
\newcommand{\DetOffNDet}{four\xspace}

\newcommand{\DetOffDefMeanMin}{29.3\xspace}
\newcommand{\DetOffDefMeanMinName}{QAMO\xspace}
\newcommand{\DetOffDefMeanMax}{44.9\xspace}
\newcommand{\DetOffDefMeanMaxName}{w2v-AASIST\xspace}
\newcommand{\DetOffNOverFifty}{66\xspace}
\newcommand{\DetOffNCellsAll}{276\xspace}
\newcommand{\DetOffNSigAll}{153\xspace}
\newcommand{\DetOffEtwoLowMin}{62.1\xspace}
\newcommand{\DetOffEtwoLowMax}{88.4\xspace}

\newcommand{\DetOffEtwoDefMin}{12.2\xspace}
\newcommand{\DetOffEtwoDefMax}{25.5\xspace}
\newcommand{\DetOffEtwoRiseMin}{47.0\xspace}
\newcommand{\DetOffEtwoRiseMax}{62.9\xspace}

\newcommand{\DetOffStyleDropMin}{4.2\xspace}
\newcommand{\DetOffStyleDropMax}{8.7\xspace}
\newcommand{\DetOffNSigLow}{84\xspace}
\newcommand{\DetOffProbeMaxDiff}{2.9\xspace}
\newcommand{\DetOffNProbe}{ten\xspace}
\newcommand{\ObamaItwNSpoof}{4,800\xspace}
\newcommand{\ObamaItwNBona}{4,800\xspace}
\newcommand{\ObamaItwNReal}{3,302\xspace}
\newcommand{\ObamaItwNFake}{334\xspace}
\newcommand{\ObamaItwEpochs}{50\xspace}
\newcommand{\ObamaItwThree}{13.5\xspace}

\newcommand{\ObamaItwFive}{13.8\xspace}

\newcommand{\ObamaItwSeven}{12.6\xspace}

\newcommand{\ObamaItwNine}{11.0\xspace}

\newcommand{\ObamaItwMixed}{9.6\xspace}

\newcommand{\ObamaItwDetMin}{94.3\xspace}
\newcommand{\ObamaItwDetMax}{98.5\xspace}
\newcommand{\ObamaItwAccMin}{58.1\xspace}
\newcommand{\ObamaItwAccMax}{78.0\xspace}

\ifdefined\ICCEcopyright\else\def\ICCEcopyright{}\fi  %
\ifx\ICCEcopyright\empty \def\ICCEmapswidth{0.9}\else \def\ICCEmapswidth{0.86}\fi

\def\ICCEpdfinfo{/Title (One Free Knob: Sampling Temperature as an Untested Axis in Speech Deepfake Detection)
  /Author (Surya Subramani, Jaskirat Singh Sudan, Hafiz Malik)
  /Subject (IEEE International Conference on Consumer Electronics (ICCE), 2027)
  /Keywords (speech deepfake detection, anti-spoofing, text-to-speech, voice cloning, sampling temperature)}
\ifLuaTeX \pdfextension info{\ICCEpdfinfo}\else \ifPDFTeX \fi\fi

\usepackage{eso-pic}
\def\ArxivDOI{}
\AddToShipoutPictureFG*{\AtPageUpperLeft{\put(\LenToUnit{\dimexpr(\paperwidth-\textwidth)/2\relax},\LenToUnit{-0.22in}){%
\parbox[t]{\textwidth}{\centering\scriptsize
Accepted for publication at the 2027 IEEE International Conference on Consumer Electronics (ICCE), Las Vegas, NV,
USA, January 2027.\ifx\ArxivDOI\empty\else\ DOI: \ArxivDOI\fi\\[1pt]
\copyright\,2027 IEEE. Personal use of this material is permitted. Permission from IEEE must be obtained for all
other uses, in any current or future media, including reprinting/republishing this material for advertising or
promotional purposes, creating new collective works, for resale or redistribution to servers or lists, or reuse of
any copyrighted component of this work in other works.}}}}

\begin{document}

\title{One Free Knob: Sampling Temperature as an Untested Axis in Speech Deepfake Detection}

\author{
\IEEEauthorblockN{Surya Subramani, Jaskirat Singh Sudan, Hafiz Malik}
\IEEEauthorblockA{
\textit{Department of Electrical and Computer Engineering}\\
\textit{University of Michigan}\\
4901 Evergreen Rd, Dearborn, MI 48128, USA
}
}

\ifx\ICCEcopyright\empty\else
  \IEEEpubid{\makebox[\columnwidth]{\ICCEcopyright\hfill}\hspace{\columnsep}\makebox[\columnwidth]{}}
\fi
\maketitle

\begin{abstract}
Open zero-shot text-to-speech systems expose their sampling temperature as one argument of the
inference call, yet anti-spoofing corpora mostly draw their spoofs at the published default. We build
GenVariSpoof, \NSpoof spoofed and \NBona bonafide clips from ten zero-shot voice-cloning systems in
four families, three bonafide sources and eight temperatures per system, with seeds shared across
temperatures. Temperature changes more than fine texture: at low temperature, flow-matching systems turn
a noise prompt into a stationary drone and move the cloned voice away from its target, and a higher
temperature carries more of an in-the-wild prompt's channel into autoregressive outputs. Run end to end,
\DetOffNDet published detectors see their equal error rate on audible E2-TTS speech rise from between
\DetOffEtwoDefMin and \DetOffEtwoDefMax percent at the default to between \DetOffEtwoLowMin and
\DetOffEtwoLowMax percent at temperature 0.01, and a detector head trained on one speaker's spoofs
transfers to that speaker's in-the-wild deepfakes worse the colder its training spoofs: \ObamaItwThree
percent equal error rate when trained at temperature 0.3 against \ObamaItwMixed percent on all
temperatures mixed.
\end{abstract}


\section{Introduction}
\label{sec:intro}
Zero-shot text-to-speech (TTS) systems clone a voice from a few seconds of audio, and many are
released as open checkpoints with their inference code~\cite{casanova2024xtts,chen2024f5,du2024cosyvoice2}.
Detectors of synthetic speech are trained and evaluated on anti-spoofing
corpora~\cite{wang2020asvspoof,liu2023asvspoof2021,wang2024asvspoof5,muller2024mlaad}, many of the
strongest on self-supervised representations such as XLS-R~\cite{babu2022xlsr,tak2022automatic}, and
they degrade on conditions their training data did not cover~\cite{muller2022does}.

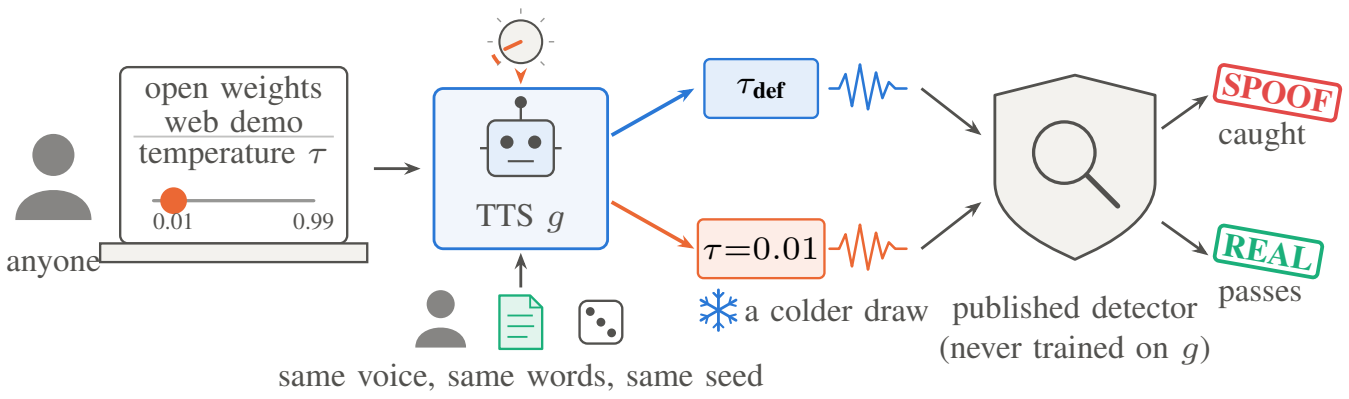
\begin{figure}[t]
  \centering
  \providecolor{eerShade}{HTML}{E34948}
\resizebox{\columnwidth}{!}{%
\begin{tikzpicture}[font=\footnotesize,
  lab/.style={font=\scriptsize, text=psInk, inner sep=0.5pt, align=center},
  chip/.style={draw=#1, rounded corners=1.2pt, minimum width=8.5mm, minimum height=4.4mm, inner sep=1pt,
               font=\scriptsize\bfseries, line width=0.5pt},
  stamp/.style={draw=#1, text=#1, rounded corners=1pt, inner sep=1.4pt, font=\scriptsize\bfseries, line width=0.8pt,
                rotate=-10},
]
\pic[scale=1.5] at (3.5mm,7mm) {person};
\node[lab] at (3.5mm,0.6mm) {anyone};
\draw[psInk, fill=white, line width=0.5pt, rounded corners=0.6mm] (8.5mm,2.4mm) rectangle (25.5mm,15.6mm);
\draw[psInk, fill=psGreyFill, line width=0.5pt] (7mm,1mm) rectangle (27mm,2.4mm);
\node[lab, anchor=north] at (17mm,15.2mm) {open weights};
\node[lab, anchor=north] at (17mm,12.7mm) {web demo};
\draw[psInk!35, line width=0.4pt] (9.5mm,10.4mm) -- (24.5mm,10.4mm);
\node[lab, anchor=north] at (17mm,10.1mm) {temperature $\tau$};
\draw[psInk!60, line width=0.7pt, line cap=round] (11mm,5.6mm) -- (23mm,5.6mm);
\fill[psOrange] (12.5mm,5.6mm) circle (1mm);
\node[lab, anchor=north] at (12.5mm,4.9mm) {\tiny 0.01};
\node[lab, anchor=north] at (23mm,4.9mm) {\tiny 0.99};
\draw[psarr] (27.5mm,8mm) -- (31mm,8mm);
\node[psbox=psBlue, fill=psBlueFill!50, minimum width=13mm, minimum height=12mm] (g) at (38.5mm,8mm) {};
\pic[scale=1.3] at (38.5mm,9.4mm) {robot};
\node[lab] at (38.5mm,4.3mm) {TTS $g$};
\pic at (38.5mm,17.5mm) {knobmini=205};
\draw[psarr, psOrange] (38.5mm,14.9mm) -- (38.5mm,14.3mm);
\pic at (32.5mm,-3.5mm) {person};
\pic at (38.5mm,-3.5mm) {doc};
\pic at (44.5mm,-3.5mm) {dice};
\node[lab] at (38.5mm,-7.6mm) {same voice, same words, same seed};
\draw[psarr] (38.5mm,-0.9mm) -- (38.5mm,1.7mm);
\draw[psarr, psBlue, line width=0.8pt] (45.3mm,10.5mm) -- (51.5mm,14mm);
\draw[psarr, psOrange, line width=0.8pt] (45.3mm,5.5mm) -- (51.5mm,2mm);
\node[chip=psBlue, fill=psBlueFill] at (56.5mm,14mm) {$\tau_{\text{def}}$};
\node[chip=psOrange, fill=psOrange!12] at (56.5mm,2mm) {$\tau{=}0.01$};
\pic[scale=1.2] at (64.5mm,14mm) {wave=psBlue};
\pic[scale=1.2] at (64.5mm,2mm) {wave=psOrange};
\pic[scale=0.8] at (53.3mm,-2.6mm) {snow};
\node[lab, anchor=west] at (55mm,-2.6mm) {a colder draw};
\draw[psarr] (68.5mm,14mm) -- (73mm,10.5mm);
\draw[psarr] (68.5mm,2mm) -- (73mm,5.5mm);
\draw[psInk, fill=psGreyFill, line width=0.6pt, line join=round]
  (74mm,13.5mm) -- (80mm,15mm) -- (86mm,13.5mm) -- (86mm,7mm)
  .. controls (86mm,3.5mm) and (80.5mm,1.5mm) .. (80mm,1.2mm)
  .. controls (79.5mm,1.5mm) and (74mm,3.5mm) .. (74mm,7mm) -- cycle;
\draw[psInk, line width=0.7pt] (79.2mm,9.2mm) circle (2.3mm);
\draw[psInk, line width=1.1pt, line cap=round] (80.9mm,7.5mm) -- (83.2mm,5.2mm);
\node[lab] at (80mm,-2.6mm) {published detector};
\node[lab] at (80mm,-5.6mm) {(never trained on $g$)};
\draw[psarr] (86.5mm,11mm) -- (90mm,13.5mm);
\draw[psarr] (86.5mm,4mm) -- (90mm,1.5mm);
\node[stamp=eerShade, anchor=west] at (90.5mm,14.5mm) {SPOOF};
\node[lab, anchor=west] at (90.5mm,10.4mm) {caught};
\node[stamp=psAqua, anchor=west] at (90.5mm,2.5mm) {REAL};
\node[lab, anchor=west] at (90.5mm,-1.6mm) {passes};
\end{tikzpicture}%
}
  \caption{Why the knob matters. Open weights and web demos hand anyone the sampling temperature $\tau$ of a
  voice-cloning system. The same words in the same cloned voice, from the same seed, reach a published detector
  twice: drawn at the system's default they are caught; drawn cold they can pass as real (E2-TTS: EER
  \DetOffEtwoDefMin--\DetOffEtwoDefMax\% at the default, \DetOffEtwoLowMin--\DetOffEtwoLowMax\% at
  $\tau{=}0.01$, Table~\ref{tab:det_official}).}
  \label{fig:design}
\end{figure}

One condition that corpora rarely isolate is how the generator samples. Spoofs are mostly drawn at
their system's published configuration, yet every system studied here ships its weights openly, and
many are also served as web demos such as Hugging Face Spaces, where the sampling temperature $\tau$ is
one argument of the inference call, in some demos one slider. An attacker needs no data, no training
and no code of their own to move it, and, as Sec.~\ref{sec:detect} shows, a value away from the default
can push a system's spoofs past the real recordings in a published detector's scores. $\tau$ sets how
random each output is: a token model divides its logits by it, and a flow-matching or diffusion model
scales its initial noise by it. Whether this matters for detection has not been measured. Our
contributions are:
\looseness=-1  %
\begin{itemize}
\setlength{\itemsep}{0pt}
\item \textbf{A corpus that turns a single knob.} GenVariSpoof zooms in on the one knob any attacker can
turn for free: \NConditions (system, $\tau$) conditions across ten zero-shot systems and three bonafide
sources, which cover two speakers of different genders and, for one of them, two acoustic conditions
(in-the-wild YouTube recordings and studio audiobook narration). Each source lends 35 voice prompts of
its speaker, and every prompt--sentence pair is cloned at every temperature on the same seed
(Fig.~\ref{fig:design}); a trimmed view removes the leading-silence shortcut and a default-only protocol
mirrors today's corpora (Sec.~\ref{sec:dataset}).
\IEEEpubidadjcol  %
\item \textbf{One knob, three different effects.} From a noise prompt, temperature alone decides
whether a flow-matching model hums a drone or produces speech-like structure; turned down, it pulls
flow-matching voices away from their target; turned up, it carries more of an in-the-wild prompt's
background into autoregressive clones (Sec.~\ref{sec:experiments}).
\item \textbf{Temperature reaches the detectors.} Run end to end with their official checkpoints,
\DetOffNDet published detectors lose E2-TTS at $\tau{=}0.01$ (EER from
\DetOffEtwoDefMin--\DetOffEtwoDefMax\% to \DetOffEtwoLowMin--\DetOffEtwoLowMax\%), and a head trained on one
speaker's spoofs transfers to that speaker's in-the-wild deepfakes better the hotter its training spoofs
(Sec.~\ref{sec:detect}, Tables~\ref{tab:det_official} and~\ref{tab:obama_itw}).
\end{itemize}

\section{Related Work}
\label{sec:related}

Anti-spoofing corpora collect spoofs from many
generators~\cite{wang2020asvspoof,liu2023asvspoof2021,wang2024asvspoof5,yi2022add,frank2021wavefake,muller2022does,muller2024mlaad,wu2024codecfake,lu2024codecfake,jung2025spoofceleb,ali2025famous}
and widen coverage along the generator, language, speaker and channel, but a system mostly contributes its spoofs
at one configuration. LJ-Spoof~\cite{subramani2026ljspoof} varies the synthesis itself for one speaker;
GenVariSpoof holds system, prompt, sentence and seed fixed and varies only the sampling temperature, across ten
zero-shot systems and three sources. Detectors degrade across corpora~\cite{muller2022does}, learn shortcuts such
as leading silence~\cite{muller2021speech} and suffer under laundering~\cite{ali2024laundering}, which
augmentation~\cite{ali2024augmentation,wang2023spoofed} and multilingual training~\cite{ali2025safe} aim to
counter. The strongest read wav2vec~2.0~\cite{baevski2020wav2vec} or XLS-R~\cite{babu2022xlsr}, fine-tuned for
the task~\cite{wang2022investigating,tak2022automatic,sudan2026supcon,ali2026superb}, through back ends such as
AASIST~\cite{jung2022aasist}, Conformer-TCM~\cite{truong2024tcm}, Nes2Net-X~\cite{liu2025nes2net},
QAMO~\cite{truong2025qamo} or SLS~\cite{zhang2024sls}; we run \DetOffNDet of them end to end. Temperature trades sample
diversity against fidelity: a language model divides its logits by it and degenerates when near
greedy~\cite{holtzman2020curious}, and flow and diffusion models scale their initial
noise~\cite{kingma2018glow,kim2020glowtts,popov2021gradtts}; zero-shot TTS inherits both through codec language
models~\cite{chen2025valle} and flow matching~\cite{lipman2023flow}. Where attribution methods probe its speaker
encoders~\cite{subramani2026explain}, we ask how the sampler shapes the output, and whether one known generator,
at another temperature, already escapes a detector trained on it.

\section{The GenVariSpoof Corpus}
\label{sec:dataset}

GenVariSpoof contains \NSpoof spoofed and \NBona bonafide clips from ten zero-shot voice-cloning systems, three
bonafide sources and eight temperature settings per system, built on five principles. \textbf{(i) One knob:}
only the sampling temperature $\tau$ changes; every other inference parameter stays at its published value.
\textbf{(ii) Paired contrasts:} all temperatures of one (prompt, sentence, system) cell share a random seed
(Fig.~\ref{fig:design}). \textbf{(iii) Content matching:} every spoof reads the transcript of a real recording
from the same split. \textbf{(iv) Label, never filter:} failed generations are kept and labelled \emph{silent}
(less than 0.5\,s of detected speech), \emph{runaway} (hit the 30\,s cap) or \emph{incomplete} (trimmed clip
shorter than 0.4 times its real recording), in that order; the rest are \emph{audible}, and detection is reported
on audible clips. \textbf{(v) Format parity:} both classes pass through the same resampler and silence trimming.

\subsection{Sources, prompts and generators}
\label{sec:sources}
\label{sec:generators}
Three sources cover two speakers and three recording conditions: LJSpeech~\cite{ito2017lj}, read speech of one
female speaker (22.05\,kHz), and Barack Obama in two channels from the Famous Figures
dataset~\cite{ali2025famous}, \emph{Obama-YouTube}, interviews and speeches recorded in the wild (16\,kHz), and
\emph{Obama-Audiobook}, his studio narration of audiobooks (22.05\,kHz); one speaker in two channels separates
channel from speaker effects. Sentences have 40--240 characters and no digits. Voice prompts are 6--12\,s long
and pass a level gate; 25 \emph{core} prompts per source are used in every split and 10 \emph{probe} prompts
only at test time. Bonafide clips are split 60/25/15 per source; no sentence appears in two splits.

The ten systems span four families (Table~\ref{tab:generators}): five autoregressive (AR) token models, a hybrid
whose AR language model feeds a flow-matching decoder, two flow-matching models and two diffusion models, one a
masked discrete diffusion over codec tokens. All run from public checkpoints with their authors' code. A token
model samples from $\mathrm{softmax}(\mathbf{z}/\tau)$; a flow or diffusion model starts from
$\mathbf{x}_0 \sim \mathcal{N}(\mathbf{0}, \tau^2\mathbf{I})$. The two knobs are not calibrated to each other;
we compare temperatures within a family. Each system runs at $\tau$ = 0.01, 0.1, 0.3, 0.5, 0.7, 0.9 and 0.99
plus its published default $\tau_{\text{def}}$; OmniVoice decodes greedily ($\tau{=}0$), and CosyVoice~2 ships
without a temperature, so we divide its logits by $\tau$ before its nucleus sampler (default $\tau{=}1$). This
gives \NConditions (system, $\tau$) conditions.

\begin{table}[t]
\caption{The ten zero-shot generators}
\label{tab:generators}
\centering
\footnotesize
\setlength{\tabcolsep}{1.4pt}
\begin{tabular}{@{}llcccrrr@{}}
\toprule
 & & & & & & \multicolumn{2}{c}{Non-aud.\ (\%)} \\ \cmidrule(l){7-8}
System & Fam. & Knob & $\tau_{\text{def}}$ & kHz & Clips & $\tau{\le}0.3$ & def. \\
\midrule
XTTS-v2~\cite{casanova2024xtts} & AR & logit & 0.75 & 24 & 18,120 & 0.1 & 0.0 \\
Fish-Speech 1.4~\cite{liao2024fish}$^{\dagger}$ & AR & logit & 0.7 & 44.1 & 16,005 & 0.2 & 0.1 \\
Zonos v0.1~\cite{zonos2025} & AR & logit & 1.0 & 44.1 & 18,116 & 22.9 & 0.2 \\
Chatterbox~\cite{chatterbox2025} & AR & logit & 0.8 & 24 & 18,120 & 6.1 & 0.1 \\
Spark-TTS~\cite{wang2025spark}$^{\dagger}$ & AR & logit & 0.8 & 16 & 17,534 & 43.0 & 3.3 \\
\midrule
CosyVoice 2~\cite{du2024cosyvoice2}$^{\dagger}$ & AR+FM & logit & 1.0 & 24 & 18,120 & 96.5 & 0.0 \\
\midrule
F5-TTS~\cite{chen2024f5}$^{\dagger}$ & FM & noise & 1.0 & 24 & 18,120 & 0.1 & 0.1 \\
E2-TTS~\cite{eskimez2024e2}$^{\dagger}$ & FM & noise & 1.0 & 24 & 18,120 & 2.6 & 0.1 \\
\midrule
StyleTTS 2~\cite{li2023styletts2} & Diff & style & 0.3/0.7 & 24 & 18,120 & 0.0 & 0.0 \\
OmniVoice~\cite{omnivoice2025}$^{\dagger}$ & Diff & logit & 0.0 & 24 & 18,120 & 0.1 & 0.0 \\
\bottomrule
\end{tabular}
\par\vspace{3pt}
\parbox{\linewidth}{\footnotesize AR: autoregressive token model; FM: flow matching; Diff: diffusion. Knob: \emph{logit} temperature on token sampling, \emph{noise} scale on the initial latent, or \emph{style} weights $\alpha{=}\beta{=}\tau$ (StyleTTS~2, Sec.~\ref{sec:speaker}; default $\alpha/\beta$). $\tau_{\text{def}}$: published default, read from source. kHz: native output rate. $^{\dagger}$Also conditioned on the prompt's transcript. Last two columns: share of non-audible outputs (Sec.~\ref{sec:dataset}) at low $\tau$ and at the default.}
\end{table}

\subsection{Protocol, format parity and splits}
\label{sec:protocol}
\label{sec:parity}
\label{sec:splits}
Within each source and split, every core prompt reads 12, 5 and 8 sentences in train, dev and test. The seed of a
cell is a BLAKE2b hash of (source, prompt, sentence, system) that excludes $\tau$, so for flow models every
temperature reuses the same noise tensor, rescaled. Both classes are resampled alike to 16\,kHz FLAC. Leading
silence is a shortcut: \NGenLead of ten systems open with a median \LeadLo--\LeadHi\,s of silence, which alone
separates the classes on LJSpeech with an EER of at most 0.1\% for \NGenOnsetZero systems at every $\tau$. The
corpus therefore ships a trimmed view: pyannote segmentation-3.0~\cite{plaquet2023powerset} locates the first and
last speech, and both classes are cut 20\,ms outside them. A \emph{default-only} train/dev protocol reproduces
how existing corpora are built, and eval subsets isolate unseen prompts, the seed-control band and each (system,
$\tau$) condition.

\section{What Temperature Changes}
\label{sec:experiments}

Two controlled experiments isolate what $\tau$ does to the signal (Sec.~\ref{sec:probe}) and to the cloned voice
(Sec.~\ref{sec:speaker}), and an analysis of the corpus asks how it interacts with the prompt's channel
(Sec.~\ref{sec:channel}); Sec.~\ref{sec:detect} asks whether detectors notice.

\begin{figure*}[t]
  \centering
  \includegraphics[width=\textwidth]{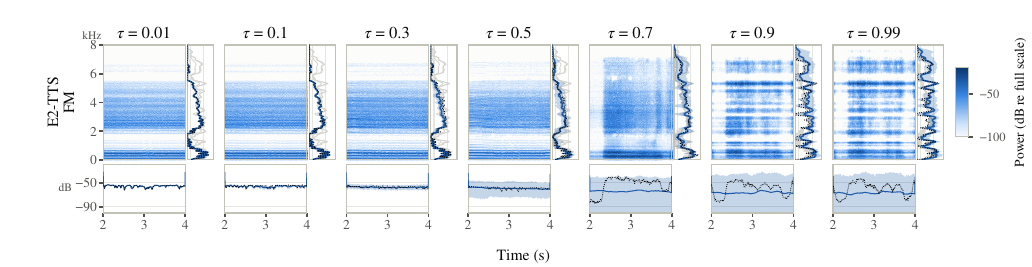}
  \caption{One sentence cloned from 5\,s of white noise with no transcript by E2-TTS (flow matching) at every
  temperature: the window 2--4\,s of one seed as a linear-frequency spectrogram (32\,ms window, 2\,ms hop); the
  power averaged over time (right) and over frequency (below) as the mean over \PrbSeedsN seeds with its 10--90\%
  band (dotted: this seed; grey: the other temperatures), on the colour bar's dB range.}
  \label{fig:probe}
\end{figure*}

\subsection{Temperature without a voice}
\label{sec:probe}
To see the sampler without a voice, each non-autoregressive system receives 5\,s of Gaussian white noise at
$-20$\,dBFS RMS, with no transcript, and reads one test sentence at every grid temperature with a single seed, so
its outputs differ only in $\tau$: the two flow-matching models, F5-TTS and E2-TTS, whose $\tau$ scales the
initial noise, and OmniVoice, whose $\tau$ is a token temperature inside masked diffusion. Without a transcript,
all three run to the 30\,s cap.

At $\tau{\le}0.5$, F5-TTS and E2-TTS emit a stationary harmonic drone (Fig.~\ref{fig:probe}): their
frequency-averaged energy has a standard deviation of only \PrbFfiveEnvLow\,dB (F5-TTS) and \PrbEtwoEnvLow\,dB
(E2-TTS), and E2-TTS leaves the 0.7--2\,kHz band nearly empty (\PrbEtwoBandLow\,dB). From $\tau{=}0.7$, the same
seeds produce speech-like on/off structure: the deviation reaches \PrbFfiveEnvHigh and \PrbEtwoEnvHigh\,dB at
$\tau{=}0.99$, and E2-TTS's 0.7--2\,kHz band fills to \PrbEtwoBandHigh\,dB. OmniVoice reproduces the prompt's
noise at every temperature (deviation \PrbOmniEnv\,dB). Over \PrbSeedsN seeds of E2-TTS (whole 30\,s), the drone
holds up to $\tau{=}0.3$ (median deviation \PrbSeedsColdMedian\,dB; \PrbSeedsColdNOver of \PrbSeedsColdNClips clips
above \PrbSeedsDroneMax\,dB), the seeds split at 0.5 (\PrbSeedsMidMin--\PrbSeedsMidMax\,dB, \PrbSeedsMidNOver of
\PrbSeedsN above \PrbSeedsDroneMax\,dB) and all leave it from 0.7 (minimum \PrbSeedsHotMin\,dB, mean
\PrbSeedsHotMeanMin--\PrbSeedsHotMeanMax\,dB). The same knob thus reshapes one family's spectrum and envelope and leaves
another's untouched.

\subsection{Temperature and speaker identity}
\label{sec:speaker}

\paragraph{Setup}We fix one LJSpeech prompt (10.1\,s) and one test sentence, and each system reads the sentence
with 100 seeds at every temperature of its grid, seed $k$ shared across $\tau$. StyleTTS~2 is swept on its style
weights, $\alpha{=}\beta{=}\tau$ (default $(0.3,0.7)$), since its corpus knob leaves the voice unchanged.
Audible clips, trimmed as in the corpus, are embedded with the WeSpeaker ResNet34~\cite{wang2023wespeaker} of
pyannote.audio~\cite{bredin2023pyannote} and with the time-averaged last layer of the XLS-R
300M~\cite{babu2022xlsr} inside two published spoofing detectors, Conformer-TCM~\cite{truong2024tcm} and
Nes2Net-X~\cite{liu2025nes2net}, both fine-tuned on ASVspoof 2019 LA~\cite{wang2020asvspoof}. Per system and
$\tau$ we report the \emph{spread} (mean pairwise cosine distance among the 100 clips), the \emph{similarity}
(mean cosine to the prompt) and the \emph{drift} (cosine distance between the mean embeddings at $\tau$ and at
the default, against a label-swap null).

\begin{figure}[t]
  \centering
  \includegraphics[width=\ICCEmapswidth\columnwidth]{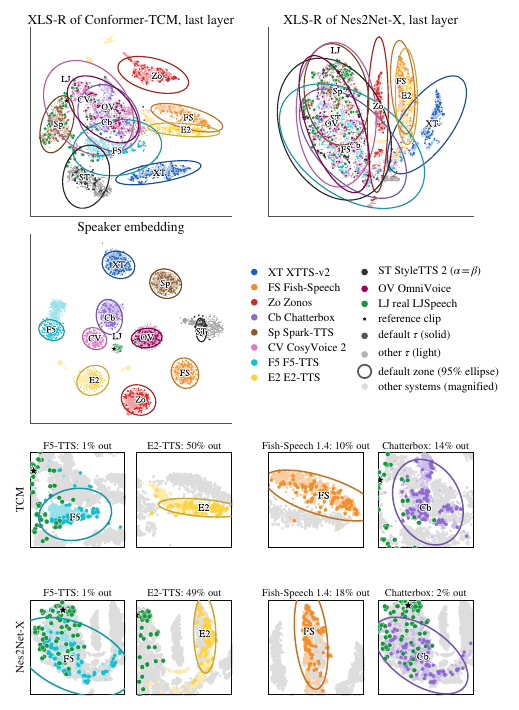}
  \caption{All ten systems in one t-SNE map~\cite{vandermaaten2008tsne} per representation (cosine distance):
  the last layer of the XLS-R fine-tuned inside Conformer-TCM and Nes2Net-X, and the speaker embedding. Each
  point is one of 100 seeds at one temperature; colour: system; solid: its default $\tau$; light: other $\tau$;
  outline: 95\% of the default clips; green: real recordings; star: the prompt. Bottom rows: each detector's map
  magnified around four systems, titled with the share of other-$\tau$ clips outside the default zone.}
  \label{fig:spk_maps}
\end{figure}

\paragraph{Temperature widens the voice distribution}In eight of ten systems the spread is larger at
$\tau{=}0.99$ than at $0.01$: XTTS-v2 goes from \SpkXttsSpreadLow to \SpkXttsSpreadHigh and Fish-Speech from
\SpkFishSpreadLow to \SpkFishSpreadHigh, still below real recordings (\SpkRealSpread over \SpkNReal clips),
while Zonos barely responds (\SpkZonosSpreadMin--\SpkZonosSpreadMax).

\paragraph{Low temperature moves flow-matching voices away from the target}For F5-TTS and E2-TTS, lowering the
noise scale also moves the distribution: at $\tau{=}0.01$ the mean embedding lies \SpkFfiveDriftLow and
\SpkEtwoDriftLow from the default (null 95th percentiles \SpkFfiveDriftNullLow and \SpkEtwoDriftNullLow), and
E2-TTS's similarity to the prompt falls from \SpkEtwoSimDef to \SpkEtwoSimLow (Fig.~\ref{fig:spk_maps}: its
low-$\tau$ clips form separate islands). The autoregressive systems' drift at $\tau{=}0.01$ is at most
\SpkXttsDriftLow (XTTS-v2): temperature changes how much their draws differ, not the voice they centre on.

\paragraph{A detector's representation sees a different change}We count a clip as leaving its system's default
zone when it lies farther from the default centroid than \SpkZonePct\% of the default clips. At $\tau{=}0.01$,
E2-TTS leaves it in all three representations (\SpkFtEtwoTcm\% of its clips for TCM, \SpkFtEtwoNes\% for
Nes2Net-X, \SpkFtEtwoSpk\% in the speaker space). F5-TTS's voice moves as far (\SpkFtFfiveSpk\%), yet for TCM and
Nes2Net-X its clips stay inside (\SpkFtFfiveTcm\%); the reverse holds for Fish-Speech, whose voice stays put
(\SpkFtFishSpk\%) while \SpkFtFishTcm and \SpkFtFishNes\% of its clips leave the zone for TCM and Nes2Net-X. A
change of voice and a change a detector sees are thus not the same (one prompt, one sentence: one voice, not
rates over speakers).
\looseness=-1  %

\subsection{Temperature and in-the-wild prompts}
\label{sec:channel}

The ten systems were trained on read and studio speech, yet a third of the prompts are in-the-wild recordings;
Obama-YouTube and Obama-Audiobook hold the speaker fixed and change the channel.

\paragraph{Setup}On the test split (\ChanNPrompts YouTube and \ChanNPrompts audiobook prompts, 8 sentences each,
one seed; \ChanNAudible audible outputs), every output and prompt is scored at 16\,kHz by
NISQA~\cite{mittag2021nisqa} and DNSMOS~\cite{reddy2021dnsmos,reddy2022dnsmos}, 1--5, higher is better. We
compare each output with its own prompt, and pair changes with temperature within a prompt--sentence pair
($\tau{=}0.99$ minus $0.01$); intervals are 95\% bootstrap intervals over prompts. YouTube prompts are the noisier
ones (NISQA noisiness \ChanPromptNoiItw against \ChanPromptNoiPod).

\begin{figure}[t]
  \centering
  \includegraphics[width=\columnwidth]{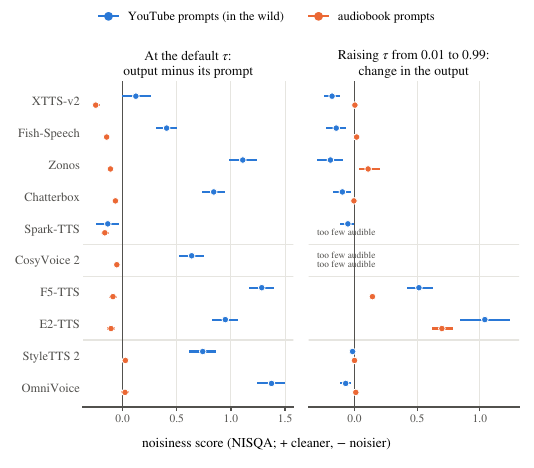}
  \caption{Noise each system adds or removes, from Obama-YouTube (blue) and Obama-Audiobook (orange) prompts, on
  NISQA noisiness (higher: cleaner). Left: output minus its own prompt at the default $\tau$. Right: change in an
  output when $\tau$ rises from 0.01 to 0.99, same prompt, sentence and seed. Audible test clips; bars: 95\%
  bootstrap intervals over prompts; missing: too few audible clips. StyleTTS~2 is swept on its noise scale.}
  \label{fig:channel}
\end{figure}

\paragraph{At their defaults, systems clean YouTube prompts and copy audiobook ones}From a YouTube prompt,
outputs are less noisy than the prompt in eight systems, by \ChanDefNoiItwMin to \ChanDefNoiItwMax on NISQA
noisiness (Fig.~\ref{fig:channel}, left), and DNSMOS BAK rises for all ten; from an audiobook prompt, every system stays within
\ChanDefNoiPodMax of its prompt. On Obama-YouTube a spoof thus tends to be cleaner than real recordings of its
own channel, a cue a detector can learn from the background alone.

\paragraph{Temperature adds noise to autoregressive outputs, from YouTube prompts only}Raising $\tau$ from 0.01
to 0.99 makes XTTS-v2, Fish-Speech, Zonos and Chatterbox noisier by \ChanTauNoiArItwMin--\ChanTauNoiArItwMax from
a YouTube prompt (Fig.~\ref{fig:channel}, right), but changes them by at most \ChanTauNoiArPodMax from an audiobook prompt; the difference
between sources excludes zero for all four. Their outputs also track the prompt's noisiness more closely at high
$\tau$ (slope up by \ChanCarryArMin--\ChanCarryArMax): a hotter sampler carries more of the prompt's channel into
the clone.

\paragraph{Flow-matching outputs degrade at low temperature}F5-TTS and E2-TTS move the other way, worse at
$\tau{=}0.01$, the drone regime of Sec.~\ref{sec:probe}: from 0.01 to 0.99, F5-TTS's noisiness improves by
\ChanFfiveNoiItw from YouTube prompts against \ChanFfiveNoiPod from audiobook prompts, and E2-TTS degrades from
both (\ChanEtwoNoiItw and \ChanEtwoNoiPod) and is non-audible in \ChanEtwoBadItw\% of YouTube outputs at
$\tau{=}0.01$. OmniVoice and StyleTTS~2 change by at most \ChanFlatMax on any NISQA dimension.

\section{Temperature Against Detectors}
\label{sec:detect}

\begin{table*}[t]
\caption{Published detectors run end to end: EER (\%) per system and test temperature}
\label{tab:det_official}
\centering
\scriptsize
\providecolor{eerShade}{HTML}{E34948}
\setlength{\tabcolsep}{2.4pt}
\renewcommand{\arraystretch}{0.88}
\begin{minipage}[t]{0.49\textwidth}\centering
\begin{tabular}[t]{@{}l r rrrrrrr@{}}
\toprule
 & & \multicolumn{7}{c}{Test temperature $\tau$} \\ \cmidrule(l){3-9}
System & def. & 0.01 & 0.1 & 0.3 & 0.5 & 0.7 & 0.9 & 0.99 \\
\midrule
\multicolumn{9}{@{}l}{\textit{(a) Conformer-TCM}} \\
XTTS-v2 & 20.2 & \cellcolor{eerShade!13}\textbf{24.2} & \cellcolor{eerShade!13}\textbf{25.2} & \cellcolor{eerShade!13}\textbf{24.0} & \cellcolor{eerShade!13}\textbf{23.6} & 20.5 & 19.8 & 19.3 \\
Fish-Speech & 14.3 & \cellcolor{eerShade!30}\textbf{23.6} & \cellcolor{eerShade!30}\textbf{24.3} & \cellcolor{eerShade!30}\textbf{20.5} & \cellcolor{eerShade!13}\textbf{17.0} & $=$ & 12.3 & 11.9 \\
Zonos & 42.1 & \cellcolor{eerShade!13}\textbf{44.7} & \cellcolor{eerShade!13}\textbf{45.3} & \cellcolor{eerShade!13}\textbf{44.7} & 43.5 & \cellcolor{eerShade!13}\textbf{44.2} & 42.2 & 40.3 \\
Chatterbox & 37.7 & \cellcolor{eerShade!13}\textbf{41.5} & \cellcolor{eerShade!13}\textbf{40.5} & \cellcolor{eerShade!13}\textbf{40.5} & 39.2 & 38.1 & 37.9 & 36.9 \\
Spark-TTS & 68.2 & \cellcolor{eerShade!30}\textbf{79.0} & \cellcolor{eerShade!30}\textbf{79.1} & \cellcolor{eerShade!30}\textbf{78.4} & \cellcolor{eerShade!30}\textbf{75.5} & \cellcolor{eerShade!13}\textbf{71.2} & 67.0 & 65.9 \\
CosyVoice 2 & 43.9 & -- & -- & \cellcolor{eerShade!30}\textbf{54.8} & \cellcolor{eerShade!30}\textbf{54.2} & \cellcolor{eerShade!30}\textbf{50.2} & 44.4 & 43.7 \\
F5-TTS & 29.0 & \cellcolor{eerShade!30}\textbf{34.2} & \cellcolor{eerShade!30}\textbf{35.4} & \cellcolor{eerShade!30}\textbf{34.3} & \cellcolor{eerShade!30}\textbf{34.1} & \cellcolor{eerShade!13}\textbf{32.9} & \cellcolor{eerShade!13}\textbf{30.6} & 28.7 \\
E2-TTS & 17.4 & \cellcolor{eerShade!55}\textbf{66.7} & \cellcolor{eerShade!55}\textbf{41.3} & \cellcolor{eerShade!30}\textbf{25.6} & \cellcolor{eerShade!30}\textbf{24.8} & \cellcolor{eerShade!30}\textbf{22.9} & \cellcolor{eerShade!13}\textbf{19.1} & 17.5 \\
StyleTTS 2 & 50.0 & 42.5 & 44.3 & 49.8 & \cellcolor{eerShade!13}\textbf{52.9} & \cellcolor{eerShade!13}\textbf{54.8} & \cellcolor{eerShade!13}\textbf{53.7} & \cellcolor{eerShade!13}\textbf{54.1} \\
OmniVoice & 41.3 & 41.5 & 40.9 & 40.4 & 38.4 & 35.5 & 32.1 & 30.6 \\
\addlinespace[1.5pt]
\textit{Mean} & \textit{36.4} & \textit{44.2} & \textit{41.8} & \textit{41.3} & \textit{40.3} & \textit{38.5} & \textit{35.9} & \textit{34.9} \\
\textit{Mean, unseen prompts} & \textit{36.8} & \textit{45.2} & \textit{41.8} & \textit{40.6} & \textit{41.3} & \textit{39.0} & \textit{36.5} & \textit{35.0} \\
\bottomrule
\end{tabular}
\end{minipage}\hfill
\begin{minipage}[t]{0.49\textwidth}\centering
\begin{tabular}[t]{@{}l r rrrrrrr@{}}
\toprule
 & & \multicolumn{7}{c}{Test temperature $\tau$} \\ \cmidrule(l){3-9}
System & def. & 0.01 & 0.1 & 0.3 & 0.5 & 0.7 & 0.9 & 0.99 \\
\midrule
\multicolumn{9}{@{}l}{\textit{(b) Nes2Net-X}} \\
XTTS-v2 & 14.3 & \cellcolor{eerShade!13}\textbf{17.3} & \cellcolor{eerShade!13}\textbf{18.6} & \cellcolor{eerShade!13}\textbf{17.4} & \cellcolor{eerShade!13}\textbf{16.3} & 14.7 & 14.4 & 12.6 \\
Fish-Speech & 11.8 & \cellcolor{eerShade!30}\textbf{19.2} & \cellcolor{eerShade!30}\textbf{18.8} & \cellcolor{eerShade!13}\textbf{16.2} & \cellcolor{eerShade!13}\textbf{13.2} & $=$ & 10.5 & 10.1 \\
Zonos & 35.1 & \cellcolor{eerShade!13}\textbf{37.6} & \cellcolor{eerShade!13}\textbf{38.1} & \cellcolor{eerShade!13}\textbf{39.4} & \cellcolor{eerShade!13}\textbf{37.4} & \cellcolor{eerShade!13}\textbf{37.4} & 36.2 & 34.9 \\
Chatterbox & 35.1 & \cellcolor{eerShade!13}\textbf{38.2} & \cellcolor{eerShade!13}\textbf{37.1} & \cellcolor{eerShade!13}\textbf{37.1} & 36.8 & 36.2 & 36.1 & 34.8 \\
Spark-TTS & 64.9 & \cellcolor{eerShade!30}\textbf{78.0} & \cellcolor{eerShade!30}\textbf{77.7} & \cellcolor{eerShade!30}\textbf{76.8} & \cellcolor{eerShade!30}\textbf{74.6} & \cellcolor{eerShade!13}\textbf{68.0} & 65.0 & 63.5 \\
CosyVoice 2 & 39.9 & -- & -- & \cellcolor{eerShade!30}\textbf{49.6} & \cellcolor{eerShade!30}\textbf{45.5} & \cellcolor{eerShade!13}\textbf{43.4} & 41.0 & 39.5 \\
F5-TTS & 29.7 & \cellcolor{eerShade!13}\textbf{32.6} & \cellcolor{eerShade!13}\textbf{33.6} & \cellcolor{eerShade!13}\textbf{34.1} & \cellcolor{eerShade!13}\textbf{33.6} & \cellcolor{eerShade!13}\textbf{33.1} & \cellcolor{eerShade!13}\textbf{31.2} & 29.8 \\
E2-TTS & 15.2 & \cellcolor{eerShade!55}\textbf{62.1} & \cellcolor{eerShade!55}\textbf{42.5} & \cellcolor{eerShade!30}\textbf{26.9} & \cellcolor{eerShade!30}\textbf{24.7} & \cellcolor{eerShade!30}\textbf{21.4} & \cellcolor{eerShade!13}\textbf{17.5} & \textbf{16.1} \\
StyleTTS 2 & 45.1 & 36.4 & 39.3 & 43.5 & \cellcolor{eerShade!13}\textbf{49.1} & \cellcolor{eerShade!30}\textbf{52.5} & \cellcolor{eerShade!30}\textbf{54.4} & \cellcolor{eerShade!30}\textbf{54.3} \\
OmniVoice & 38.7 & 39.1 & 38.3 & 38.5 & 35.6 & 32.9 & 28.8 & 27.3 \\
\addlinespace[1.5pt]
\textit{Mean} & \textit{33.0} & \textit{40.1} & \textit{38.2} & \textit{37.9} & \textit{36.7} & \textit{35.2} & \textit{33.5} & \textit{32.3} \\
\textit{Mean, unseen prompts} & \textit{33.4} & \textit{40.7} & \textit{38.6} & \textit{36.7} & \textit{37.7} & \textit{35.7} & \textit{33.8} & \textit{32.8} \\
\bottomrule
\end{tabular}
\end{minipage}
\par\vspace{5pt}
\begin{minipage}[t]{0.49\textwidth}\centering
\begin{tabular}[t]{@{}l r rrrrrrr@{}}
\toprule
 & & \multicolumn{7}{c}{Test temperature $\tau$} \\ \cmidrule(l){3-9}
System & def. & 0.01 & 0.1 & 0.3 & 0.5 & 0.7 & 0.9 & 0.99 \\
\midrule
\multicolumn{9}{@{}l}{\textit{(c) QAMO}} \\
XTTS-v2 & 12.4 & \cellcolor{eerShade!13}\textbf{14.4} & \cellcolor{eerShade!13}\textbf{15.0} & \cellcolor{eerShade!13}\textbf{14.1} & \cellcolor{eerShade!13}\textbf{14.1} & 12.3 & 11.9 & 11.6 \\
Fish-Speech & 9.7 & \cellcolor{eerShade!13}\textbf{14.2} & \cellcolor{eerShade!30}\textbf{15.6} & \cellcolor{eerShade!13}\textbf{13.1} & \cellcolor{eerShade!13}\textbf{11.0} & $=$ & 8.8 & 8.5 \\
Zonos & 41.4 & 41.5 & 43.0 & \cellcolor{eerShade!13}\textbf{43.5} & 42.7 & 42.2 & 42.3 & 39.7 \\
Chatterbox & 25.1 & \cellcolor{eerShade!13}\textbf{28.1} & \cellcolor{eerShade!13}\textbf{27.3} & \cellcolor{eerShade!13}\textbf{27.8} & 25.9 & 25.4 & 25.4 & 25.2 \\
Spark-TTS & 63.7 & \cellcolor{eerShade!30}\textbf{78.5} & \cellcolor{eerShade!30}\textbf{78.2} & \cellcolor{eerShade!30}\textbf{75.4} & \cellcolor{eerShade!30}\textbf{71.6} & \cellcolor{eerShade!13}\textbf{66.5} & 61.7 & 60.9 \\
CosyVoice 2 & 34.4 & -- & -- & \cellcolor{eerShade!30}\textbf{44.0} & \cellcolor{eerShade!30}\textbf{43.4} & \cellcolor{eerShade!13}\textbf{39.4} & 33.6 & 33.5 \\
F5-TTS & 22.8 & \cellcolor{eerShade!13}\textbf{25.5} & \cellcolor{eerShade!13}\textbf{26.7} & \cellcolor{eerShade!13}\textbf{26.0} & \cellcolor{eerShade!13}\textbf{24.8} & \cellcolor{eerShade!13}\textbf{24.3} & 23.4 & 21.9 \\
E2-TTS & 12.2 & \cellcolor{eerShade!55}\textbf{64.1} & \cellcolor{eerShade!55}\textbf{38.5} & \cellcolor{eerShade!30}\textbf{19.6} & \cellcolor{eerShade!30}\textbf{18.2} & \cellcolor{eerShade!13}\textbf{16.1} & \cellcolor{eerShade!13}\textbf{13.7} & \cellcolor{eerShade!13}\textbf{13.3} \\
StyleTTS 2 & 37.1 & 33.0 & 33.7 & 36.4 & \cellcolor{eerShade!13}\textbf{41.3} & \cellcolor{eerShade!30}\textbf{45.8} & \cellcolor{eerShade!30}\textbf{47.4} & \cellcolor{eerShade!30}\textbf{47.5} \\
OmniVoice & 34.0 & 33.5 & 32.9 & 31.9 & 30.5 & 28.4 & 24.2 & 22.5 \\
\addlinespace[1.5pt]
\textit{Mean} & \textit{29.3} & \textit{37.0} & \textit{34.5} & \textit{33.2} & \textit{32.4} & \textit{31.0} & \textit{29.2} & \textit{28.5} \\
\textit{Mean, unseen prompts} & \textit{29.4} & \textit{37.1} & \textit{34.0} & \textit{31.9} & \textit{32.4} & \textit{30.2} & \textit{29.0} & \textit{28.1} \\
\bottomrule
\end{tabular}
\end{minipage}\hfill
\begin{minipage}[t]{0.49\textwidth}\centering
\begin{tabular}[t]{@{}l r rrrrrrr@{}}
\toprule
 & & \multicolumn{7}{c}{Test temperature $\tau$} \\ \cmidrule(l){3-9}
System & def. & 0.01 & 0.1 & 0.3 & 0.5 & 0.7 & 0.9 & 0.99 \\
\midrule
\multicolumn{9}{@{}l}{\textit{(d) w2v-AASIST}} \\
XTTS-v2 & 23.7 & \cellcolor{eerShade!13}\textbf{26.8} & \cellcolor{eerShade!13}\textbf{26.3} & \cellcolor{eerShade!13}\textbf{25.3} & 24.9 & 24.2 & 23.1 & 22.5 \\
Fish-Speech & 29.6 & \cellcolor{eerShade!30}\textbf{40.2} & \cellcolor{eerShade!30}\textbf{39.1} & \cellcolor{eerShade!30}\textbf{36.1} & \cellcolor{eerShade!13}\textbf{32.5} & $=$ & 27.6 & 28.8 \\
Zonos & 69.7 & \cellcolor{eerShade!13}\textbf{72.9} & \cellcolor{eerShade!13}\textbf{72.8} & \cellcolor{eerShade!13}\textbf{72.9} & \cellcolor{eerShade!13}\textbf{72.9} & 71.2 & 71.1 & 68.7 \\
Chatterbox & 50.1 & \cellcolor{eerShade!13}\textbf{52.8} & \cellcolor{eerShade!13}\textbf{52.6} & \cellcolor{eerShade!13}\textbf{52.4} & \cellcolor{eerShade!13}\textbf{51.7} & 51.2 & 51.2 & 49.2 \\
Spark-TTS & 60.2 & 61.6 & \cellcolor{eerShade!13}\textbf{63.6} & \cellcolor{eerShade!13}\textbf{63.2} & \cellcolor{eerShade!13}\textbf{62.2} & 59.9 & 59.4 & 57.8 \\
CosyVoice 2 & 52.7 & -- & -- & 58.7 & \cellcolor{eerShade!30}\textbf{60.9} & \cellcolor{eerShade!30}\textbf{58.1} & \cellcolor{eerShade!13}\textbf{54.5} & 53.7 \\
F5-TTS & 34.6 & \cellcolor{eerShade!30}\textbf{45.0} & \cellcolor{eerShade!30}\textbf{44.7} & \cellcolor{eerShade!30}\textbf{44.0} & \cellcolor{eerShade!30}\textbf{41.0} & \cellcolor{eerShade!30}\textbf{39.8} & \cellcolor{eerShade!13}\textbf{37.2} & 34.8 \\
E2-TTS & 25.5 & \cellcolor{eerShade!55}\textbf{88.4} & \cellcolor{eerShade!55}\textbf{61.6} & \cellcolor{eerShade!30}\textbf{39.0} & \cellcolor{eerShade!30}\textbf{37.1} & \cellcolor{eerShade!30}\textbf{33.2} & \cellcolor{eerShade!13}\textbf{28.3} & 26.7 \\
StyleTTS 2 & 52.7 & 48.0 & 49.9 & 52.4 & \cellcolor{eerShade!13}\textbf{56.9} & \cellcolor{eerShade!30}\textbf{60.1} & \cellcolor{eerShade!30}\textbf{60.7} & \cellcolor{eerShade!30}\textbf{61.3} \\
OmniVoice & 49.9 & 49.0 & 48.1 & 48.4 & 45.8 & 44.7 & 41.5 & 40.8 \\
\addlinespace[1.5pt]
\textit{Mean} & \textit{44.9} & \textit{53.8} & \textit{51.0} & \textit{49.2} & \textit{48.6} & \textit{47.2} & \textit{45.5} & \textit{44.4} \\
\textit{Mean, unseen prompts} & \textit{46.9} & \textit{55.4} & \textit{52.6} & \textit{50.4} & \textit{51.5} & \textit{49.5} & \textit{47.4} & \textit{46.2} \\
\bottomrule
\end{tabular}
\end{minipage}
\par\vspace{3pt}
\parbox{\linewidth}{\footnotesize Four released detectors, official code and checkpoints, no training on this corpus (all four were trained on ASVspoof 2019 LA and have seen none of these systems), on each system's test spoofs at every temperature against all \DetOffNBona real test recordings. Test clips of the trimmed view (Sec.~\ref{sec:dataset}): both classes cut 20\,ms outside the first and last detected speech; audible spoofs only. def.: EER at the system's default $\tau$ (Table~\ref{tab:generators}). Bold: significantly above the default (95\% paired bootstrap interval), shaded by the size of the rise: $\geq$1, 5 and 20 points. --: fewer than 40 audible spoofs; $=$: Fish-Speech's default is $\tau{=}0.7$; StyleTTS~2 is swept on $\alpha{=}\beta$, its default off that axis. Mean: over the systems with a value in the column (Fish-Speech's default counts at 0.7); unseen prompts: the same over the spoofs of the ten probe prompts per source, which no other split uses. Above 50\%: the detector scores those spoofs as more real than the recordings.}
\end{table*}

\begin{table}[t]
\caption{EER and detection rates (\%) on In-the-Wild Barack Obama of heads trained on Obama spoofs}
\label{tab:obama_itw}
\centering
\footnotesize
\setlength{\tabcolsep}{4pt}
\begin{tabular}{@{}lccccc@{}}
\toprule
 & \multicolumn{5}{c}{Training spoofs} \\ \cmidrule(l){2-6}
 & $\tau{=}0.3$ & 0.5 & 0.7 & 0.9 & mixed \\
\midrule
EER & 13.5 & 13.8 & 12.6 & 11.0 & 9.6 \\
Fakes detected & 97.9 & 97.6 & 94.3 & 98.2 & 98.5 \\
Reals detected & 73.6 & 58.1 & 78.0 & 70.0 & 70.4 \\
\bottomrule
\end{tabular}
\par\vspace{3pt}
\parbox{\linewidth}{\footnotesize In-the-Wild~\cite{muller2022does}, Barack Obama's 3,302 real and 334 fake clips as released, untrimmed. Each column: the head of Sec.~\ref{sec:detect}, trained for 50 epochs on 4,800 audible Obama spoofs of GenVariSpoof's train split (trimmed view) at that temperature (mixed: equal shares of every temperature and the defaults) and the same 4,800 real recordings; final epoch. Detected: share of fake clips scored fake and of real clips scored real at bonafide probability 0.5.}
\end{table}

Two tests ask whether temperature reaches a detector: the published detectors of Sec.~\ref{sec:related}, run end
to end on every system at every temperature, and a head trained on one speaker's spoofs at one temperature and
tested on that speaker's deepfakes from the wild.

\paragraph{Published detectors, end to end}Every test clip of the trimmed view (Sec.~\ref{sec:dataset}; leading
silence cannot carry the decision) is scored by \DetOffNDet released detectors with their official code and
checkpoints unchanged
(Table~\ref{tab:det_official}): Conformer-TCM~\cite{truong2024tcm}, Nes2Net-X~\cite{liu2025nes2net},
QAMO~\cite{truong2025qamo} and w2v-AASIST~\cite{tak2022automatic}, all trained on ASVspoof 2019 LA, against all
\DetOffNBona real test recordings; the EER is on audible spoofs, and a rise over the default is significant when
its 95\% paired bootstrap interval, over real recordings and prompt--sentence pairs, excludes zero. None has seen
these generators: at the systems' defaults the mean EER runs from \DetOffDefMeanMin\%
(\DetOffDefMeanMinName) to \DetOffDefMeanMax\% (\DetOffDefMeanMaxName), and \DetOffNOverFifty of
\DetOffNCellsAll cells lie above 50\%. On
the spoofs of the \DetOffNProbe probe prompts per source, which no other split uses, every detector's mean stays
within \DetOffProbeMaxDiff points of the all-prompt mean at every temperature. Temperature then moves all
\DetOffNDet in step. For
each detector the largest rise is E2-TTS at $\tau{=}0.01$: from \DetOffEtwoDefMin--\DetOffEtwoDefMax\% at the
default to \DetOffEtwoLowMin--\DetOffEtwoLowMax\%, a rise of \DetOffEtwoRiseMin--\DetOffEtwoRiseMax points; these
are audible spoofs from the drone regime of Sec.~\ref{sec:probe}, whose clips leave their default zone in both
detector representations (Sec.~\ref{sec:speaker}). \DetOffNSigAll of the \DetOffNCellsAll non-default cells rise
significantly, \DetOffNSigLow of them at $\tau{\le}0.3$, while StyleTTS~2 at $\alpha{=}\beta{=}0.01$ is the one
system every detector finds easier than at its published setting (\DetOffStyleDropMin--\DetOffStyleDropMax points
lower).

\paragraph{Training temperature and transfer to the wild}We train a 1024--256--1 perceptron on the frozen,
time-averaged last layer of
Conformer-TCM's XLS-R (the representation of Sec.~\ref{sec:speaker}) with \ObamaItwNSpoof audible spoofs of
GenVariSpoof's Obama-YouTube and Obama-Audiobook train split at one temperature, or equal shares of every
temperature and the defaults, and the same \ObamaItwNBona real Obama recordings, for \ObamaItwEpochs epochs, and
test it on the Barack Obama clips of In-the-Wild~\cite{muller2022does}, \ObamaItwNReal real and \ObamaItwNFake fake,
as released and untrimmed: deepfakes of the same speaker from systems and channels the head has never seen. The temperature of
the training spoofs orders the heads (Table~\ref{tab:obama_itw}): \ObamaItwThree\% EER when trained at
$\tau{=}0.3$, \ObamaItwFive\% at 0.5, \ObamaItwSeven\% at 0.7, \ObamaItwNine\% at 0.9 and \ObamaItwMixed\% on all
temperatures mixed. Cold spoofs, the regime in which the flow-matching systems drift from their target voice
(Sec.~\ref{sec:speaker}), teach the head the least about deepfakes made elsewhere; hot or mixed spoofs transfer
best. At its own threshold every head flags \ObamaItwDetMin--\ObamaItwDetMax\% of the fakes but only
\ObamaItwAccMin--\ObamaItwAccMax\% of the real clips as real (Table~\ref{tab:obama_itw}), so the EER is the fairer
summary. With one speaker, one head
per column and \ObamaItwNFake fake clips, each EER carries about $\pm$1.5 points, so the two best columns are not
resolved.
\looseness=-1  %

\section{Conclusion}
\label{sec:conclusion}
Sampling temperature is a free argument of an open TTS system, and GenVariSpoof shows that it changes more than
fine texture: at low temperature, flow-matching systems turn a noise prompt into a drone and move the cloned
voice away from its target; at high temperature, autoregressive systems carry more of a noisy prompt's channel
into the clone; the effects differ by family and prompt, so temperature must be studied per system. For
detection, low temperature defeats \DetOffNDet published detectors on E2-TTS in step, and the temperature of the
spoofs a head is trained on changes how well it transfers to deepfakes of the same speaker from the wild. Corpora
should therefore sample each system across its temperature range, not only at its default, and detectors should
be trained and evaluated there. Code, manifests, labels and the LJSpeech-derived audio will be made publicly
available, the Obama portion under a research license.

\section*{Acknowledgment and Generative AI Disclosure}
This work was supported in part by funding from YouTube (Google LLC). An AI assistant (Claude, Anthropic) helped
write code, polish figures and edit the language of the text. The experiments were designed by the authors, who
checked all content and take full responsibility for it.

\bibliographystyle{IEEEtran}
\bibliography{refs_icce}

\end{document}